\documentclass[a4paper,fleqn]{cas-sc}

\usepackage[numbers]{natbib}
\usepackage{textcomp}
\usepackage{url}
\usepackage{verbatim}
\usepackage{cancel}

\definecolor{revisiongreen}{RGB}{0,120,55}

\newcommand{\Pop}{\mathrm{pop}} 
\newcommand{\Vol}{\mathrm{vol}} 

\begin{document}
\let\WriteBookmarks\relax
\def\floatpagepagefraction{1}
\def\textpagefraction{.001}

\shorttitle{Separating Field Scaling From Support Geometry}
\shortauthors{K. Abbas et~al.}

\title [mode = title]{Separating Field Scaling from Support Geometry in Multifractal Analysis}

\author[1]{Kinan Abbas}
\cormark[1]
\ead{kinan.abbas@ens-lyon.fr}

\author[1]{Stéphane G. Roux}

\author[2]{Janka Lengyel}

\author[1]{Nicolas B. Garnier}

\affiliation[1]{organization={CNRS, ENS de Lyon, LPENSL, UMR 5672},
                postcode={69342},
                postcodesep={},
                city={Lyon Cedex 07},
                country={France}}

\affiliation[2]{organization={Carl von Ossietzky Universität Oldenburg, School of Mathematics and Science, Institute of Physics, ForWind - Center for Wind Energy Research},
                city={Oldenburg},
                citysep={},
                postcode={26129},
                country={Germany}}

\cortext[cor1]{Corresponding author}
\nonumnote{E-mail: \{firstname.lastname\}@ens-lyon.fr (Kinan Abbas, Stéphane G. Roux, Nicolas B. Garnier).}

\begin{abstract}
Multifractal analysis of fields observed on an irregular support must separate the fluctuations of the field from the geometry of the support. Filling the unobserved locations with zeros mixes the two and changes the estimated scaling exponents. We study this effect by comparing volume normalization, which divides a local sum by the size of the neighborhood, with population normalization, which divides it by the number of available observations. We also separate this choice from the locations used for global averages. For positive fields ($A\in\mathbb{R}^+$) analyzed with averaging kernels, we relate the volume-normalized, population-normalized and box-counting exponents through the dimension of the support, and show that population normalization removes this dimension from the exponents. For signed fields ($A\in\mathbb{R}$) analyzed with top-hat wavelets, zero-filling adds a term driven by the support alone, whereas population-normalized coefficients keep the exponents of the field. A scaling argument shows that, for a signed field with Hurst exponent $0<H<1$ on a support of dimension $D_0<d$, the volume-normalized top-hat exponents are those of the support and no longer depend on the field. Experiments on lacunar lognormal cascades and on multifractal random walks observed on several supports show that population-normalized quantities recover the reference scaling.
\end{abstract}


\maketitle

\section{{Introduction}}
\label{sec:introduction}

\noindent {\bf Context.}
Multifractal analysis characterizes spatial heterogeneity through the scaling of mass distributions or signal fluctuations \cite{Halsey1986,Mandelbrot1974,leonarduzzi2016p}.
In practice, this amounts to estimating scaling exponents of moments of various orders of multiscale quantities over a selected range of scales. When observations are available at irregularly distributed locations, the multiscale quantities may thus depend on the geometry of the locations. If zeros artificially replace unobserved locations, local averages change, which can alter the estimated scaling exponents. This raises the question of how to distinguish the scaling of the observed field amplitude from the effects of its spatial support. 
This question arises in several fields, such as urban geography \cite{batty1994fractal}, hydrology \cite{Gires2012} and the analysis of time series with gaps \cite{WrenchParashar2025}.

\noindent {\bf Related works.}
Normalized convolution handles incomplete data by separating sample values from availability weights
\cite{KnutssonWestin1993,Pham2006}.
For binary weights, its simplest form averages the available observations within a neighborhood.
Support effects have also been studied in multifractal analysis. The effect of zeros has mostly been documented for rainfall, Verrier et al.\ examined biases caused by zero values and used support-weighted averages and moments to characterize variability within the occupied support
\cite{verrier2011multiscaling}. 
De Montera et al.\ \cite{deMontera2009} and Gires et al. \cite{Gires2012} showed that the alternation of rain and no rain biases the estimates of universal multifractal parameters, and Gires et al.\ \cite{Gires2013} included the zeros in the cascade model itself. Zeros are also part of classical cascade models, through the beta model \cite{Frisch1978,Mandelbrot1974,KahanePeyriere1976} and its beta-lognormal extension \cite{OverGupta1996}. 
{In these models, the random deletion of cells changes the scaling exponents by a term that depends only on the dimension of the support. We obtain the same term in Section~\ref{sec:positive}, as the difference between the exponents of the two normalizations.}

The methods above deal with positive fields. For signed fields, multifractal analysis is usually based on increments or on wavelet coefficients, with the wavelet-transform modulus maxima method \cite{Arneodo2000} and wavelet leaders \cite{Jaffard2004,Wendt2009}. These methods assume that the field is known at every location of the grid.
For fields with gaps, Frick et al.\ \cite{frick1998wavelet} restored the zero mean of a continuous wavelet on the available samples by adjusting an additional parameter at each scale and position, with the aim of estimating the spectrum of time series.

Here the zero mean is obtained without any adjustment, by normalizing the {ball} and the {shell} of the top-hat wavelet by their own populations, and the aim is different: we relate the resulting scaling exponents to the geometry of the support.

For nonuniformly sampled processes in one or two dimensions, Roux et al.\ introduced multiscale operators that avoid interpolation outside the observation support \cite{roux2023analysis}. Subsequently,
Lengyel et al.\  analyzed marked spatial point processes \cite{lengyel2025bivariate,lengyel2022local,roux2022local} using normalized wavelet-like coefficients and local $L^p$ aggregations related to wavelet leader methods for multifractal analysis \cite{leonarduzzi2016p}. 
These works showed empirically that what we call population normalization below recovers the reference spectrum of the field, but they gave no theoretical explanation for it.

Averaging only over observed locations, as explicitly detailed in the present work, is close to classical estimators that use boxes centered on a set of points, such as generalized dimensions \cite{HentschelProcaccia1983} and the sandbox method \cite{TelFulopVicsek1989}.
These studies motivate a distinction between two choices:
the normalization used to construct a local multiscale
quantity and the locations used to calculate its global
moments.
A local sum can be normalized by the volume of the neighborhood, so that unobserved locations count as zeros, which we call volume normalization, or by the number of available observations in the neighborhood, which we call population normalization.
Changing either choice can change the estimated exponent, even when the observed field is unchanged.
The question addressed here is how these choices affect
scaling estimates and under which conditions population normalization recovers the reference scaling.

\medskip

\noindent {\bf Goals and contributions.}
This work gives a unified framework to analyze how the geometry of the observation support enters multiscale scaling estimates. {Two types of fields are considered.} Positive fields, such as multiplicative cascades, are analyzed with averaging kernels. Signed fields {with Hurst exponent $0<H<1$ \cite{mandelbrot1968fractional}}, such as multifractal random walks, are analyzed with zero-mean top-hat wavelets and their local ${L}^p$ aggregations, referred to here as top-hat $p$-leaders. The contributions are as follows:

\begin{itemize}
    \item First, we separate two choices that are usually mixed: the normalization of a local quantity and the locations used for its global average. 
    \item Second, for positive fields, we relate the volume-normalized, population-normalized and box-counting exponents through the support {box-counting} dimension $D_0$, and show that population normalization removes this dimension from the estimated exponents. The resulting shift is the one known for beta-lognormal cascades \cite{OverGupta1996}; we show that it comes from the normalization and that it holds for a support imposed on the field afterwards.
    \item Third, for signed fields, we extend the two normalizations to top-hat coefficients. We give an exact identity between the two types of coefficients and predict that, for a signed field with regularity {$0<H<1$}, zero-filling replaces the exponents of the field by those of the support.
    \item Fourth, we test these results on lacunar lognormal cascades, complete cascades on Sierpiński and random supports, and multifractal random walks on random, Sierpiński, and {carpet} supports. For the multifractal random walk on the Sierpiński support, we also compare the exponents of the volume-normalized and population-normalized top-hat coefficients with the predicted ones.
\end{itemize}

We show that the scaling of population-normalized local averages, top-hat coefficients and, numerically, leaders allows us to recover the intrinsic scaling exponents of the field, specifically when the support is independent of the measurements. 
This is in strong contrast with volume-normalized quantities, whose scaling at best mixes the field and the support, and at worst reflects only the support. The relations between exponents are obtained by scaling arguments and are then tested numerically.

The article is organized as follows. Section~\ref{sec:framework} defines the observation support, occupied volume and local mass, the two local normalizations, as well as the two global averages. Section~\ref{sec:positive} deals with positive fields: it relates the scaling exponents of various local averages to those of the classical box-counting algorithm and tests these various relations on lacunar lognormal cascades. Section~\ref{sec:signed} addresses signed fields, defining various top-hat coefficients and $p$-leaders, and tests their scaling relations on multifractal random walks observed on different supports. Section~\ref{sec:conclusion} discusses our findings and concludes the article.

\section{{Common Framework: Observations on an Irregular Support}}
\label{sec:framework}
\label{sec:convolution}
This section defines the quantities used for both types of fields: the observation support, the local sums, their two normalizations, and the global averages from which moment functions are built.
We consider fields defined on a $d$-dimensional space, continuous or sampled on a regular grid; the formalism extends directly to point processes.

\subsection{{Field and Observation Support}}
Let $A(x)$ denote a scalar field observed at a subset of locations on a $d$-dimensional grid $\{1,\dots,N\}^d$. The grid is regular with unit spacing and $N$ locations along each direction; we call these locations pixels and, for $d=2$, the grid an image. We describe the observation support
using the indicator
\begin{equation}
    S(x)=
    \begin{cases}
        1, & \text{if an observation is available at } x,\\
        0, & \text{otherwise}.
    \end{cases}
    \label{eq:support-indicator}
\end{equation}
The field values and their availability are distinct: an observed value may be positive, negative, or zero.
For the convolution formulas below, we extend $A(x)$ by zero where $S(x)=0$. The indicator $S(x)$ retains the distinction  between these unobserved locations and observed zero values.

\subsection{{Averaging Kernel, Local Mass and Occupied Volume}}
\label{sec:kernel}

We use the {ball} kernel based on the unit ball in $\mathbb{R}^d$:
\begin{align}
    K(x)    &= 
    \begin{cases}
        1, & \text{if } \|x\| \le 1,\\
        0, & \text{otherwise}.
    \end{cases}             \label{eq:def:box:mother}\\
    K_a(x)  &= K(x/a),      \label{eq:def:box}
\end{align}
where $a$, the radius of the ball, is the {scale}. We use the Euclidean norm for $\|\cdot\|$ and describe the formalism in an arbitrary space dimension $d$, but focus on $d=2$ in the examples. The integral of $K_a$ over $\mathbb{R}^d$ is the {ball} volume $V_a=c_d a^d$ where $c_d$ is the volume of the unit ball in dimension $d$ (so $c_2=\pi$).

We define the effective ---~or occupied~--- volume $k_a(x)$ and the local mass $M_a(x)$ as
\begin{align}
k_a(x) &= (K_a*S)(x) = \int_{\mathbb R^d}K_a(x-y)S(y)\,dy \quad \text{or} \quad \sum_{y}K_a(x-y)S(y), \label{eq:continuous-local:mass} \\
M_a(x) &= (K_a*A)(x) = \int_{\mathbb R^d}K_a(x-y)A(y)\,dy \quad \text{or} \quad \sum_{y}K_a(x-y)A(y), \label{eq:continuous-local:value}
\end{align}
where, in each line, the integral is the continuous formulation and the sum is its discrete counterpart on the unit-spaced grid, with $y$ running over the pixel locations. This amounts to considering the field $A(x)$ and its support indicator $S(x)$ as constant within each pixel cell.
In the discrete case, $k_a(x)$ simply counts the occupied locations in the ball of radius $a$ centered around $x$; this is also known as the sandbox coefficient \cite{TelFulopVicsek1989}.
The ball of radius $a$ centered at $x$ contains the pixels $y$ such that $\|x-y\|\le a$, that is, about $c_d a^d$ pixels. Centers whose ball extends beyond the image are excluded; we denote by ${\cal F}_a$ the set of the remaining centers.

\subsection{{Local Normalization}}
\label{sec:local_averages}

We now define two different coefficients $T_{\Vol}(a,x)$ and $T_{\Pop}(a,x)$ by normalizing the local mass $M_a(x)$ differently.

\medskip
\noindent {\bf {Volume-Normalized Average}.}
If the averages are performed disregarding the occupancy, we simply have {the volume-normalized average} 
\begin{equation}
T_{\Vol}(a,x) = M_a(x) / V_a = M_a(x) / (c_d a^d)
    \label{eq:average-zeros}
\end{equation}
 In this equation,  empty locations do not contribute to the numerator but are included in the denominator.

\medskip
\noindent {\bf {Population-Normalized Average}.}
If, on the contrary, we weight the averages according to the effective volume $k_a(x)$, we have {the population-normalized average}
\begin{equation}
    T_{\Pop}(a,x) = M_a(x) / k_a(x)
    \label{eq:average-occupied}
\end{equation}

This average {is defined only where} $k_a(x)>0$, {which holds at all scales for every $x$ such that $S(x)=1$.} Equations~\eqref{eq:average-zeros}
and~\eqref{eq:average-occupied} give the exact identity
\begin{equation}
    T_{\Pop}(a,x) = \frac{c_d a^d}{k_a(x)}T_{\Vol}(a,x).
    \label{eq:average-normalization}
\end{equation}
Thus, the {volume-normalized and population-normalized} averages differ by the inverse fraction of occupied locations in the {ball}.

\medskip

\subsection{{Global Averaging}}
\label{sec:global_averages}

{Moment functions} are defined as global averages of the coefficients $T_{\Vol}(a,x)$ or $T_{\Pop}(a,x)$ raised to the power $q$. We describe here how such global averages can be computed. For a given size $a$, we denote by $\#\mathcal F_a$ the cardinality of the set $\mathcal F_a$ of valid centers defined in Section~\ref{sec:kernel}. We thus typically have $\#\mathcal F_a \sim (N-2a)^d \sim N^d$ if $a\ll N$.
Using the support indicator $S(x)$ defined in \eqref{eq:support-indicator}, two slightly different global averages can be defined, over either all "valid" pixels in ${\cal F}_a$ ("full" average), or only occupied pixels $x$ such that $S(x)=1$ ("support" average). For a quantity $G(a,x)$, they read
\begin{align}
    \langle G(a,x)\rangle_{\mathrm{full}}
        &=\frac{1}{\#\mathcal F_a} \sum_{x\in\mathcal F_a}G(a,x), 
        \label{eq:global:full} \\
    \langle G(a,x)\rangle_{\mathrm{support}}
        &=\frac{\sum_{x\in\mathcal F_a}G(a,x)S(x)}      {\sum_{x\in\mathcal F_a}S(x)} 
        \label{eq:global:support} 
\end{align}

When considering the {volume-normalized} local averages including zeros, $G(a,x)=T_{\Vol}(a,x)^q$, the two global averages can be computed whereas for the {population-normalized} local averages over occupied locations, $G(a,x)=T_{\Pop}(a,x)^q$, we have to restrict ourselves to occupied pixels ($S(x)=1$, which implies $k_a(x)>0$) and hence we consider only $\langle. \rangle_{\mathrm{support}}$.

\section{{Positive Fields: Analysis with Averaging Kernels}}
\label{sec:positive}
{This section deals with positive fields, $A(x)\geq0$, such as multiplicative cascades, using the {coefficients} $T_{\Vol}$ and $T_{\Pop}$ of Section~\ref{sec:framework}. We define three moment functions, relate their exponents to each other and to box counting, and test these relations on lacunar lognormal cascades.}

\subsection{{Moment Functions}}
Three moment functions are built from the averages $T_{\Vol}$ and $T_{\Pop}$ and from the two global averages of Section~\ref{sec:framework}.
Each {moment function} is expected to behave as a power law of the scale $a$, with an exponent that depends on $q$:

\begin{alignat}{3}
    &Z_{\mathrm{full}}^{T_{\Vol}}(q,a)    &&= \langle T_{\Vol}(a,x)^q\rangle_{\mathrm{full}}         
        &&\sim a^{\zeta_{\mathrm{full}}^{T_{\Vol}}(q)}\,,             \label{eq:scaling_zeros_full} \\
    &Z_{\mathrm{support}}^{T_{\Vol}}(q,a) &&= \langle T_{\Vol}(a,x)^q\rangle_{\mathrm{support}}    
        &&\sim a^{\zeta_{\mathrm{support}}^{T_{\Vol}}(q)}\,,          \label{eq:scaling_zeros_support} \\
    &Z_{\mathrm{support}}^{T_{\Pop}}(q,a)                  &&= \langle T_{\Pop}(a,x)^q\rangle_{\mathrm{support}}  
        &&\sim a^{\zeta_{\mathrm{support}}^{T_{\Pop}}(q)}\,.                           \label{eq:scaling_occupied_support}
\end{alignat}
The first two use the same coefficients $T_{\Vol}(a,x)$ but on different sets of centers $x$. The last two use the same set of centers $x$ but coefficients $T_{\Vol}$ and $T_{\Pop}$ obtained with different local normalizations, volume-normalized and population-normalized, respectively. 

Because the full average \eqref{eq:scaling_zeros_full} uses all centers, it may include balls with no observation and hence with $T_{\Vol}(a,x)=0$. Although these centers do not contribute to $Z_{\mathrm{full}}^{T_{\Vol}}(q,a)$ when $q>0$, they have an infinite contribution when $q<0$. We therefore consider $Z_{\mathrm{full}}^{T_{\Vol}}$ for $q>0$ only. The "support" averages \eqref{eq:scaling_zeros_support} and \eqref{eq:scaling_occupied_support} do not have this restriction.

\subsection{{Relations between Scaling Exponents}}
\label{sec:box:scalings}

We first compare the global averages \eqref{eq:global:full} and \eqref{eq:global:support} for a quantity $G(a,x)$ that we assume only varies at scales larger than $a$ ---~which is the case of the coefficients introduced in Section \ref{sec:local_averages} because they are local averages on the scale $a$. We can thus assume that $G(a,y)=G(a,x)$ for all points $y$ in the ball of radius $a$ centered around $x$. This allows us to rewrite both sums in \eqref{eq:global:full} and \eqref{eq:global:support} using coarse-grained sums on disjoint balls of radius $a$. There are typically $(N/a)^d$ such balls in the system, so $(N/a)^d$ different terms in \eqref{eq:global:full}. For a scale-invariant support $S$ with box-counting dimension $D_0\le d$, there are typically only $(N/a)^{D_0}$ of these balls that are centered on a point $x$ with a non-vanishing support indicator $S(x)\neq0$, so $(N/a)^{D_0}$ different non-vanishing terms in \eqref{eq:global:support}. 
We also note that $S(x)$ in \eqref{eq:global:support} should be replaced with a coarse-grained $S_a(x)$ on scale $a$, such that $S_a(x)=1$ if $k_a(x)>0$ and 0 otherwise. This $S_a$ is used only in the coarse-grained argument below and in box counting; all the support averages are computed with $S$.
If we further assume that the local quantity $G(a,x)$ vanishes when there are no observations in the ball, so $S_a(x)=0$ ---~which is the case for the coefficients $T_{\Vol}(a,x)$ and $T_{\Pop}(a,x)$ that are both proportional to $M_a(x)$~---,
the coarse-grained versions of \eqref{eq:global:full} and \eqref{eq:global:support} only differ by their normalization, {\em i.e.}, by the number of terms in their sums. We thus obtain the general "coarse-grained" scaling relation

\begin{align}
\frac{\langle G(a,x)\rangle_{\mathrm{full}}}
{\langle G(a,x)\rangle_{\mathrm{support}}} \sim \frac{(N/a)^{D_0}}{(N/a)^d} \label{eq:full_vs_support}
\end{align}
so for $G(a,x)=T_{\Vol}(a,x)^q$ this leads to 
\begin{equation}
    \boxed{\zeta_{\mathrm{full}}^{T_{\Vol}}(q) - \zeta_{\mathrm{support}}^{T_{\Vol}}(q)=d-D_0 \,.}
    \label{eq:zeta:rel_global}
\end{equation}

To compare the moments of the volume-normalized $T_{\Vol}$ and the population-normalized $T_{\Pop}$, we raise \eqref{eq:average-normalization} to the power $q$, and use the "support" global average. Assuming that $T_{\Pop}(a,x)$ and $k_a(x)$ are independent, which holds when the field is independent of its support, we may expect that 
\begin{align}
\frac{\langle T_{\Pop}(a,x)^q\rangle_{\mathrm{support}}}
{\langle T_{\Vol}(a,x)^q\rangle_{\mathrm{support}}} \sim \frac{a^{dq}}{\langle k_a(x)^q \rangle_{\mathrm{support}}} \sim \frac{a^{dq}}{a^{D_0q}} \,,
\end{align}
where we have assumed a scale invariance of the support, so that $k_a(x)\sim a^{D_0}$ for all $x$ and $a$. This holds exactly for deterministic self-similar supports and only on average for random ones.
Therefore
\begin{equation}
    \boxed{\zeta_{\mathrm{support}}^{T_{\Pop}}(q)-\zeta_{\mathrm{support}}^{T_{\Vol}}(q) =q(d-D_0) \,.}
    \label{eq:zeta:rel_local}
\end{equation}

{Subtracting} \eqref{eq:zeta:rel_global} from \eqref{eq:zeta:rel_local} then leads to
%
\begin{equation}
    \boxed{\zeta_{\mathrm{support}}^{T_{\Pop}}(q)-\zeta_{\mathrm{full}}^{T_{\Vol}}(q) =(q-1)(d-D_0).}
    \label{eq:combined-shift}
\end{equation}

Equation \eqref{eq:zeta:rel_global} shows that including or excluding the unoccupied centers (such that $S(x)=0$) in the global averages defining the moment functions changes the scaling exponents by a constant shift $d-D_0$.
Equation \eqref{eq:zeta:rel_local} shows that counting or ignoring the unoccupied locations in the local averages changes the scaling exponents by a term proportional to $q$.
Equation \eqref{eq:combined-shift} describes the change from volume normalization on all valid centers to population normalization on occupied centers. 

\subsection{{Box Counting as a Reference}}

Box counting characterizes the support geometry by counting occupied boxes at different scales~\cite{Mandelbrot1974}. To characterize a field $A$ on such a support, a direct extension considers the mass within each box \cite{Halsey1986}. 
We relate here the box-counting scaling exponents to the ones defined above in \eqref{eq:scaling_zeros_support}.
The domain of $N^d$ pixels is partitioned into $N^{\rm eff}(a)=(N/a)^d$ non-overlapping boxes of side length $a$ centered at $\{x_i\}$, $i=1,\dots,N^{\rm eff}(a)$. To obtain non-overlapping neighborhoods, we use here cubic boxes of side $a$, that is, balls of the $L^\infty$ norm; this changes the constant $c_d$ but not the scaling in $a$, and $M_a(x_i)$ denotes here the corresponding mass of the box centered at $x_i$.
The moment functions are then defined using the total mass $M_a(x_i)$ contained in each box ---instead of a local average as in \eqref{eq:average-zeros} or \eqref{eq:average-occupied}--- and then computing its moments of order $q$ globally over the $N^{\rm eff}(a)$ boxes. This second stage uses a global "support" sum that is directly related to the "support" average \eqref{eq:global:support}:
\begin{align}
    Z_{\rm bc}(q,a) &= \sum_{i=1}^{N^{\rm eff}(a)} M_a({x_i})^q S_a({x_i}) 
    \quad \text{where } S_a(x) = 1 \text{ if } k_a(x)>0, \quad 0 \text{ otherwise}\,, \\
    &\sim Z_{\rm bc}(0,a) \times \langle M_a(x)^q \rangle_{\mathrm{support}}  \label{eq:occupied}\\
    &\sim a^{\zeta_{\rm bc}(q)}.                                        \label{eq:scaling_bc}
\end{align}

For $q=0$, $Z_{\rm bc}(0,a)$ is by construction independent of the field $A$ and counts the number of occupied boxes, which we have used in \eqref{eq:occupied} to relate the sum and the average. The scaling of this number with $a$ defines the {box-counting} dimension $D_0 = -\zeta_{\rm bc}({0})$, which characterizes the support $S$ only. {For the self-similar supports considered here, it coincides with the Hausdorff dimension.}

Other moment orders characterize the distribution of mass across the support.
For $q=1$, $Z_{\rm bc}(1,a)=\sum_x A(x)$ is a constant because it is the total mass of the field.
The box-counting analysis recovers the theoretical scaling exponents of multiplicative cascades as long as $|q|$ does not exceed a characteristic value $q^*$ that depends on the cascade parameters.

\medskip

To relate our scaling exponents to the box-counting ones, we compare \eqref{eq:scaling_zeros_support} and \eqref{eq:scaling_bc}. Firstly, we use \eqref{eq:average-zeros} to get $M_a(x){\propto} a^d T_{\Vol}(a,x)$. Secondly, we assume that the "support" average \eqref{eq:global:support} used in \eqref{eq:scaling_bc} on $N^{\rm eff}(a)=(N/a)^d$ non-overlapping boxes behaves exactly the same as if it were performed on all $\#{\cal F}_a$ possible overlapping boxes. Thirdly, we use the scale invariance of the support to note that this average typically involves $Z_{\rm bc}(0,a) \sim (N/a)^{D_0}$ occupied boxes out of the $N^{\rm eff}(a)=(N/a)^d$ non-overlapping ones available at scale $a$. We thus have
\begin{align}
    Z_{\rm bc}(q,a) &\sim (N/a)^{D_0} a^{dq} Z_{\mathrm{support}}^{T_{\Vol}}(q,a) \,,
\end{align}
so 
\begin{equation}
    \boxed{\zeta_{\rm bc}(q) - \zeta_{\mathrm{support}}^{T_{\Vol}}(q) = dq - D_0 \,.}
    \label{eq:zeta:rel_bc}
\end{equation}
To obtain \eqref{eq:zeta:rel_local} and \eqref{eq:zeta:rel_bc}, we have assumed that the field $A(x)$ and its support indicator $S(x)$ are independent, as well as a scale invariance of $S(x)$, {\em i.e.}, that the support geometry is monofractal and characterized entirely by the global dimension $D_0$. In the example case of a synthetic lacunar cascade described in Section~\ref{sec:cascade} below, the scaling of $S(x)$ is explicitly independent of the multifractal amplitudes of the field $A(x)$ generated by the cascade.

Subtracting \eqref{eq:zeta:rel_bc} {from} the local normalization shift \eqref{eq:zeta:rel_local} leads to a relationship between the population-normalized exponent and the box-counting exponent:
\begin{equation}
    \boxed{\zeta_{\mathrm{support}}^{T_{\Pop}}(q) = \zeta_{\rm bc}(q) + D_0(1-q) \,.}
    \label{eq:box-pop-relation}
\end{equation}

\begin{figure}[pos=!tbp]
    \centering
    \includegraphics[width=\textwidth]{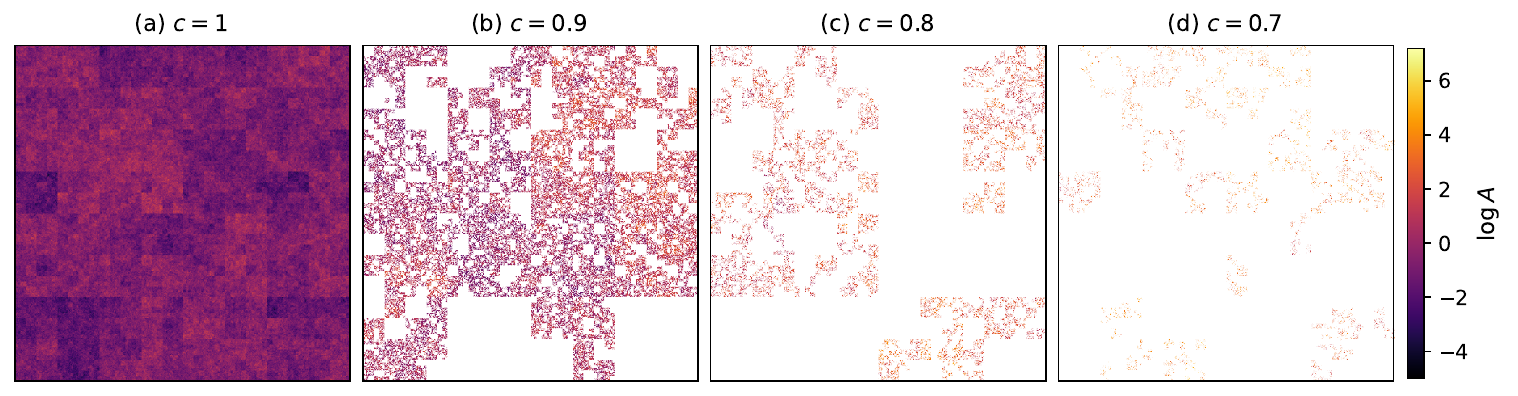}
   \caption{Realizations of the lognormal cascade with {$m=0.05$} and retention probabilities $c=1$, $0.9$, $0.8$, and $0.7$. {Occupied pixels represent $100\%$, $34.31\%$, $8.56\%$, and $2.60\%$ of the $2048\times2048$ grid, respectively.} Colors show the log-amplitude $\log A$ on a common scale for the four panels, from dark (small values) to bright (large values). Empty pixels ($A=0$) are left white.}
    \label{fig:lacunarity-grid}
\end{figure}

\subsection{Example: Lacunar Lognormal Cascade}
\label{sec:cascade}

\noindent {\bf Cascade Definition} 
We consider a two-dimensional random multiplicative lognormal cascade \cite{Mandelbrot1974,ChenLiSuomala2025}. Starting from the unit square, each square is divided into $2\times2$ sub-squares at every generation.

The lognormal multiplier is
\begin{equation}
    \omega=2^{-U},
    \qquad
    U\sim\mathcal{N}\left(m,{\sigma^2}\right),
\end{equation}
where {the variance $\sigma^2$ sets the multifractality. We take $\sigma^2=2m/\ln 2$, so that a single parameter $m$ controls the cascade's intermittency. This definition
gives $\mathbb{E}[\omega]=1${, which makes the cascade conservative on average}.

\noindent {\bf Lacunarity} is introduced by setting each multiplier to zero with probability $1-c$. Otherwise, the multiplier is divided by $c$:
\begin{equation}
    \widetilde{\omega}=
    \begin{cases}
        \omega/c, & \text{with probability } c,\\
        0,   & \text{with probability } 1-c.
    \end{cases}
\end{equation}
The term lacunarity usually refers to a gliding-box measure of the gaps in a set \cite{AllainCloitre1991,Plotnick1996}; here it simply denotes the fraction of deleted locations.
{This lognormal cascade with random deletions is known as the beta-lognormal cascade \cite{Schertzer1989,langousis2007intensity}.} 
{The multipliers are independent across squares and generations \cite{Mandelbrot1974,ChenLiSuomala2025}. Starting from $A_0=1$, the density in a child square $Q'\subset Q$ is}
\begin{equation}
    {A_{j+1}(Q')=A_j(Q)\widetilde{\omega}_{j+1,Q'}.}
    \label{eq:cascade-recursion}
\end{equation}
{Here, $j$ denotes the generation, $Q$ a parent square, and $Q^{\prime}\subset Q$ one of its children. The value $A_j(Q)$ is the amplitude assigned to $Q$ at generation $j$.}
{After $J$ generations, the sampled field is $A=A_J$ on an $N\times N$ grid, with $N=2^J$.} {At dyadic scales, the boxes used for box counting coincide with the construction squares of the cascade.}

Therefore, $\mathbb{E}[\widetilde{\omega}]=1$, and the expected mass remains constant across generations. The parameter $c$ is the retention probability. At the final generation $J$, the cells with positive amplitudes form the occupied support of the sampled field $A(x)=A_J(x)$.

\noindent {\bf Support geometry}

We describe its geometry by the indicator {\eqref{eq:support-indicator}, which for the cascade becomes}
\begin{equation}
    {S(x)=
    \begin{cases}
        1 & \text{if}~ A(x)>0,\\
        0 & \text{if}~ A(x)=0.
    \end{cases}}
    \label{eq:support-indicator-cascade}
\end{equation}
Thus, $S(x)$ records whether a location is occupied, while $A(x)$ gives its amplitude. Since the lognormal weights are strictly positive, zeros arise only from deleting cells. For $c=1$, each cell is occupied at any generation $j$; decreasing $c$ produces more empty regions. The retained squares define a fractal-percolation construction \cite{RamsSimon2014,ChenLiSuomala2025}.
As the retention probability $c$ is independent of the cascade multiplier $\omega$, the support $S(x)$ and the field $A(x)$ are independent.
Figure~\ref{fig:lacunarity-grid} shows realizations generated with different retention probabilities.

\noindent {\bf Theoretical Exponents.} For the dyadic fractal-percolation support of this cascade, $c>1/4$ gives a positive probability of survival as the number of generations increases. Conditioned on survival, its {box-counting} dimension is almost surely \cite{RamsSimon2014,ChenLiSuomala2025}
\begin{equation}
    {D_0=2+\log_2(c).}
    \label{eq:support-dimension-theory}
\end{equation}

For the beta-lognormal cascade~\cite{veneziano2005maximum,langousis2007intensity} the expected (generation-wise) partition-sum exponent is
\begin{equation}
    {\boxed{\begin{aligned}
        {\zeta_{\rm bc}^{\mathrm{th}}}(q)
        &=(q-1)\left[2+\log_2(c)-mq\right]\\
        &=(q-1)(D_0-mq).
    \end{aligned}}}
    \label{eq:theoretical-cascade-spectrum}
\end{equation}

Thus, ${\zeta_{\rm bc}^{\mathrm{th}}}(0)=-D_0$ and ${\zeta_{\rm bc}^{\mathrm{th}}}(1)=0$.
Estimates from finite-size realizations may differ, particularly at large moment orders.

\noindent {\bf Box-counting exponents} are identical to the theoretical ones, as long as $|q|<q^*=\sqrt{D_0/m}$.

\noindent {\bf Population-normalized exponents} are thus obtained by substituting \eqref{eq:theoretical-cascade-spectrum} into \eqref{eq:box-pop-relation}, which leads to
\begin{equation}
    \zeta_{\mathrm{support}}^{T_{\Pop}}(q) = -mq(q-1) \,, \label{eq:scaling:cascade}
\end{equation}
so these scaling exponents do not depend on $D_0$. This clearly illustrates that using population-normalized coefficients with a "support" global average removes the influence of the support geometry.

\begin{figure}[pos=!tbp]
    \centering
    \includegraphics[width=.75\textwidth]{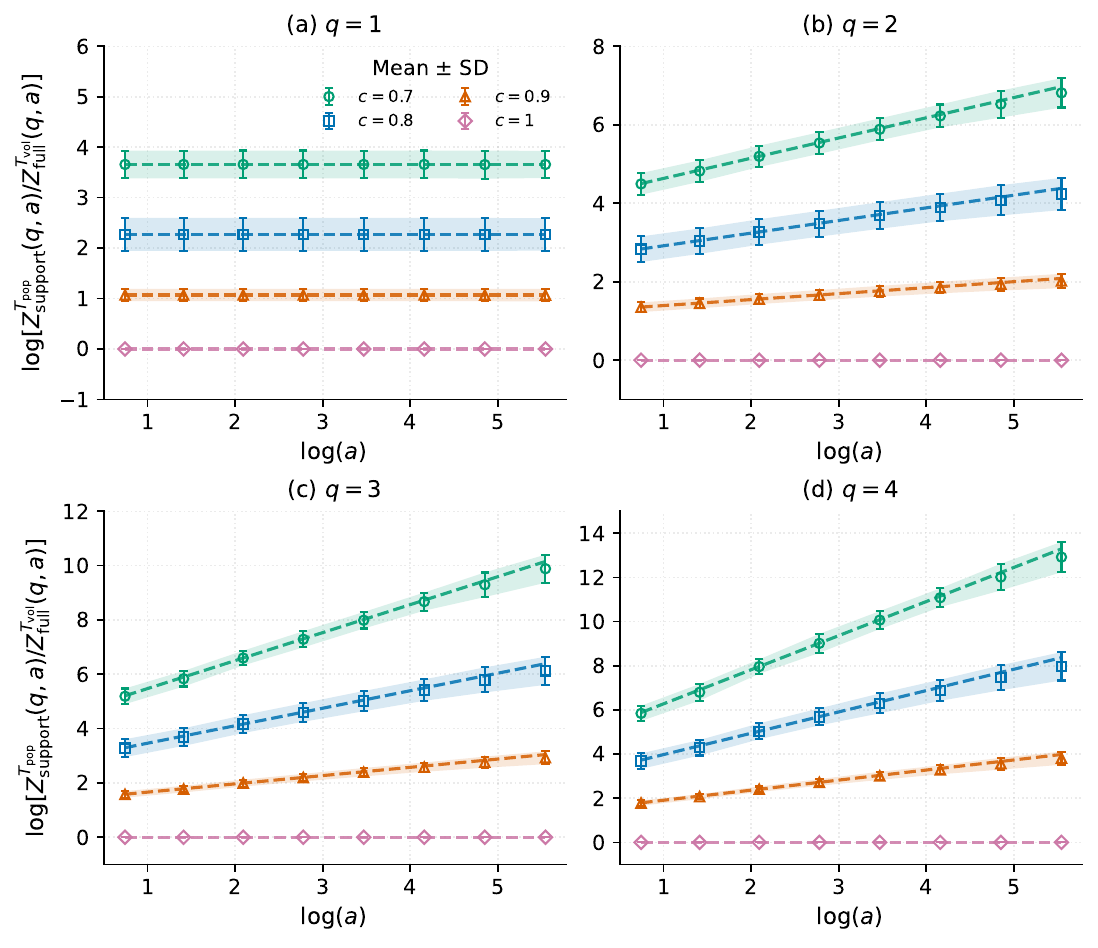}
    \caption{Log-moment difference
    $\log Z_{\mathrm{support}}^{T_{\Pop}}(q,a)-\log Z_{\mathrm{full}}^{T_{\Vol}}(q,a)$
    plotted against $\log(a)$ for lognormal cascades with retention
    probabilities $c=0.7,0.8,0.9,1$ and moment orders $q\in\{1,2,3,4\}$.
    For each $c$, markers show the mean log-moment difference over
    ten realizations, with error bars indicating $\pm$ one sample
    standard deviation. Dashed lines show the predicted slope
    $(q-1)(d-D_0)$ from \eqref{eq:combined-shift}.}
    \label{fig:normalization-shift}
\end{figure}

\subsection{Numerical Validation}
\label{sec:validation}
We generate ten independent realizations on a $2048\times2048$ grid with $m=0.05$ and four retention probabilities, $c=0.7$, $0.8$, $0.9$ and $1$. The corresponding {box-counting} dimension $D_0$ and critical order $q^*$ are then $(1.49, 5.45)$, $(1.68, 5.79)$, $(1.85, 6.08)$ and $(2, 6.32)$.
The volume-normalized and population-normalized local averages are computed by discrete convolution using \texttt{LomPy} \cite{Lengyel2024LomPy}, for 8 values of the scale $a$ from $2$ to $256$ pixels, one octave apart. 
We then compute the moment functions \eqref{eq:scaling_zeros_full}, \eqref{eq:scaling_zeros_support} and \eqref{eq:scaling_occupied_support} and compare them in pairs for the same scale $a$ and order $q$, see Figures~\ref{fig:normalization-shift} and \ref{fig:box-counting-comparison}. 

We first test relation \eqref{eq:combined-shift} between the population-normalized and the full volume-normalized moment functions. Figure~\ref{fig:normalization-shift} shows $\log Z_{\mathrm{support}}^{T_{\Pop}}(q,a)-\log Z_{\mathrm{full}}^{T_{\Vol}}(q,a)$ against $\log a$ for $q=1$ to $4$ and four retention probabilities. For $c=1$ the support is complete, the two normalizations are identical, and the difference is zero at all scales. For $q=1$ the difference is nearly constant across scales for every $c$, consistent with the factor $(q-1)$. For $q\geq2$ the difference grows faster when $c$ is smaller and follows the predicted slope $(q-1)(d-D_0)$ at small and intermediate scales. At the largest scales the measured curves fall slightly below the prediction, particularly for large $q$ and small $c${, which we attribute to finite-size effects}.

We then test relation \eqref{eq:box-pop-relation} {against} box counting. 
Figure~\ref{fig:box-counting-comparison} shows the difference between the logarithms of the box-counting moment function $Z_{\rm bc}(q,a)$ and of $Z_{\mathrm{support}}^{T_{\Pop}}(q,a)$ for $q=-2$, $1$, $2$, and $3$. For $q=1$ the difference is constant across scales. For the other moment orders, the measured differences follow the predicted slope $(q-1)D_0$ for all retention probabilities.
\begin{figure}[pos=!htbp]
    \centering
    \includegraphics[width=.75\textwidth]{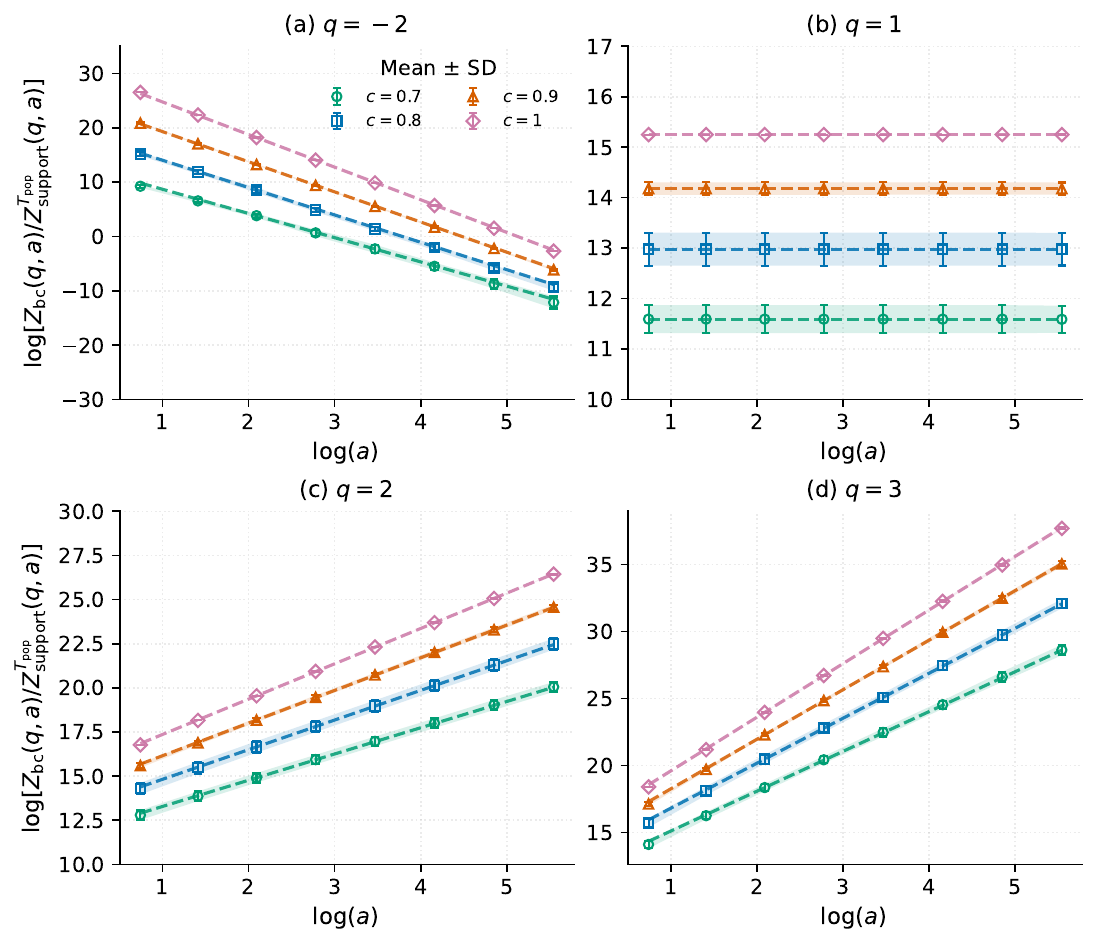}
        \caption{Log-moment difference $\log Z_{\rm bc}(q,a)-\log Z_{\mathrm{support}}^{T_{\Pop}}(q,a)$ plotted against $\log(a)$ for lognormal cascades with retention probabilities $c=0.7,0.8,0.9,1$ and moment orders $q=-2,1,2,3$. Here $Z_{\rm bc}(q,a)$ is the box-counting moment function, and $Z_{\mathrm{support}}^{T_{\Pop}}(q,a)$ is the population-normalized moment function. For each $c$, markers show the mean difference over ten realizations, and error bars extend one sample standard deviation on either side of the mean. Dashed lines have the predicted slope $(q-1)D_0$ from \eqref{eq:box-pop-relation}, with $D_0=2+\log_2(c)$, and are anchored to the corresponding mean difference at the fourth scale.}
    \label{fig:box-counting-comparison}
\end{figure}

To confirm that the scaling exponent $\zeta_{\mathrm{support}}^{T_{\Pop}}(q)$ does not depend on the support, as stated by \eqref{eq:scaling:cascade}, we additionally conduct the following analysis on a complete cascade ---~defined with $c=1$, {\em i.e.}, with no lacunarity~--- that we assume is observed on a specific support only: all values of the field $A(x)$ that are at points $x$ outside the specific support are dropped.
We use a Sierpiński triangle support of {box-counting} dimension $D_0=\log 3/\log 2\simeq1.58$, generated with GenFrac \cite{GenFrac} (Fig.~\ref{fig:cascade-supports}a), and a random support with $D_0=2$ (Fig.~\ref{fig:cascade-supports}b). {The Sierpinski triangle and dusts are, for example, classical models of urban built-up form in quantitative geography \cite{batty1994fractal,thomas2008morphology}}. The random support is obtained by drawing positions uniformly on the grid, with a number of draws equal to approximately $20\%$ of the grid size, and removing duplicates. The Sierpiński support is the same for all realizations, whereas the random support is redrawn for each one.
We use all available scales to estimate the scaling exponents $\zeta_{\mathrm{support}}^{T_{\Pop}}(q)$ by a linear regression in the log-log coordinates, for $q$ between $-5$ and $5$, and we compare them with the reference $-mq(q-1)$ in Fig.~\ref{fig:cascade-supports}c for the lacunar cascades and in Fig.~\ref{fig:cascade-supports}d for the two specific observation supports, where we show the mean and standard deviation obtained from 10 realizations. All scaling exponent estimates stay close to the reference, both for negative and positive moment orders, and both for lacunar cascades and complete cascades on specified supports. The largest deviations from the analytical expression are observed for the lacunar cascades when $q$ approaches the critical value $q^*$, while these deviations are smaller when using a prescribed support.

\begin{figure}[pos=!htbp]
    \centering

    \includegraphics[width=.75\textwidth]{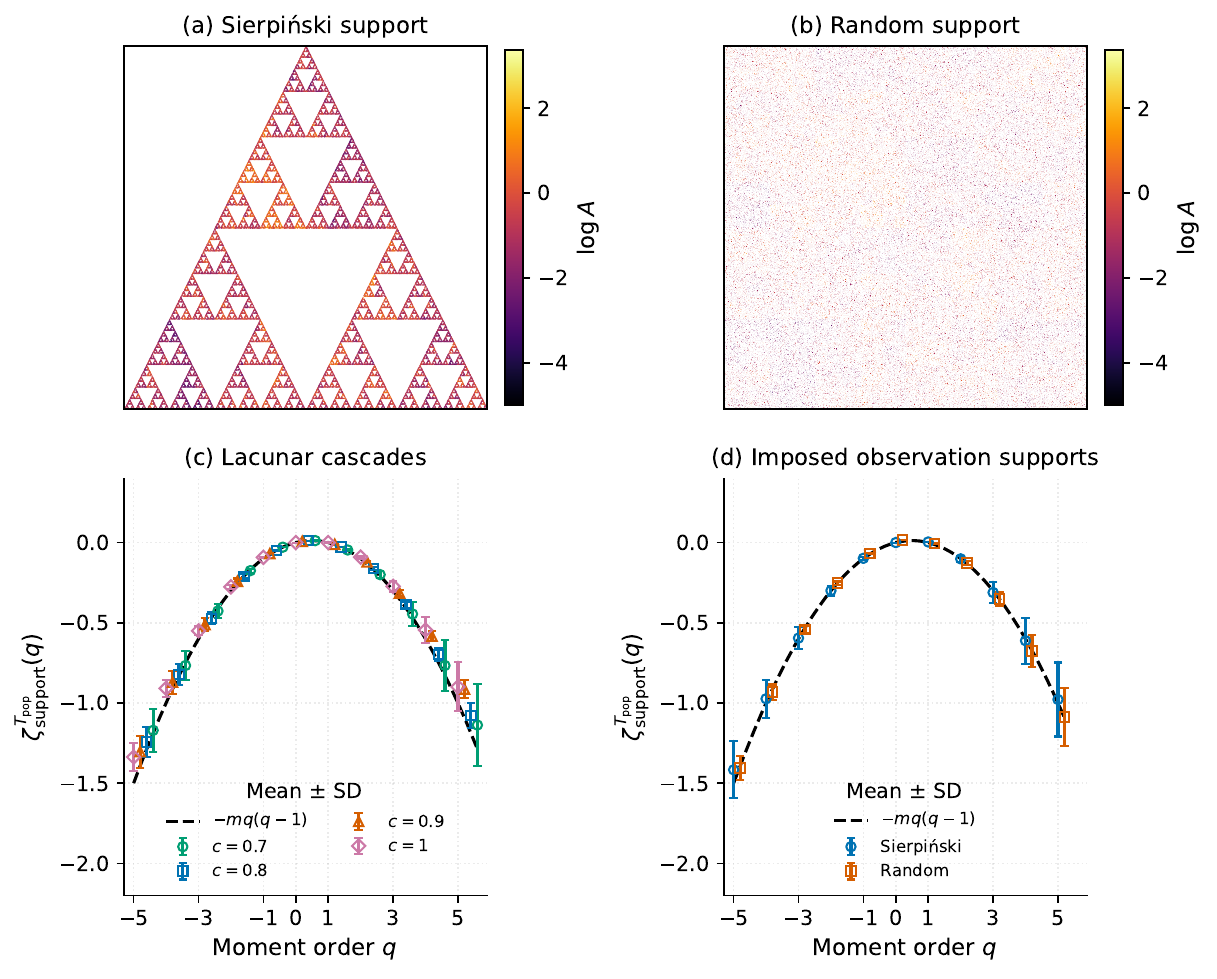}
    
    \caption{Scaling analysis of lognormal cascades (with $c=1$) sampled on
    (a) a Sierpiński support {with $1.94\%$ of the grid pixels available}
    and (b) a random support {with $18.13\%$ available pixels}.
    Colors represent log-amplitudes{.}
    {The population-normalized exponents $\zeta_{\mathrm{support}}^{T_{\Pop}}(q)$ are shown
    for (c) lacunar cascades with retention probabilities $c=0.7$, $0.8$,
    $0.9$, and $1$, and (d) the complete cascade observed on the two
    supports shown above. In (d), blue} circles and orange squares correspond to the
    Sierpiński and random supports, respectively.
    Dashed curves show the reference spectrum $-mq(q-1)$
    with $m=0.05$.}
    \label{fig:cascade-supports}
\end{figure}

\section{{Signed Fields: Top-Hat Wavelets and Leaders}}
\label{sec:signed}
This section deals with signed fields. We define top-hat coefficients and leaders with the two volume and population normalizations, and explicitly state the relations between the scaling exponents of their various moment functions. We then test these relations on a multifractal random field observed on four supports.

\subsection{From Local Averages to Wavelet Coefficients}
Simple local averages are not suited to analyzing signed fields: as $a$ decreases, a local average tends toward the local value rather than zero, so its moments follow the field's amplitude rather than its fluctuations. Also, positive and negative values cancel inside the ball. Fluctuation exponents therefore require zero-mean kernels, such as increments or wavelet coefficients, which give vanishing coefficients for a locally constant amplitude. We use a top-hat wavelet, written as the difference between two local averages, so that each of them can be volume-normalized or population-normalized as in Section~\ref{sec:framework}.

\subsection{Extension to Top-Hat Coefficients}

The preceding analysis distinguishes local normalization from the locations used for global averaging. We apply the same
distinction to fluctuation measurements by replacing local averages with top-hat coefficients~\cite{roux2023analysis,lengyel2025bivariate}.
In ${\mathbb R}^d$, using balls as in Section~{\ref{sec:kernel}}, we write the mother wavelet
\begin{align}
\Psi_1(x) &= K_1(x) - \left( K_{2^{1/d}}(x) - K_1(x) \right) \label{eq:tophat:mother}   
\end{align}
with $K_a(x)$ the ball kernel defined in \eqref{eq:def:box} (so $K_1=K$). By construction, $\Psi_1(x)=1$ inside the unit ball of volume $c_d$ and $\Psi_1(x)=-1$ in a surrounding shell with the same volume $c_d$, so the integral of $\Psi_1$ over ${\mathbb R^d}$ is exactly 0. The first term in \eqref{eq:tophat:mother} corresponds to the central ball ($K_1(x)$), which is the unit disk in $d=2$; the second term corresponds to the outer shell ($K_{2^{1/d}}(x) - K_1(x)$), which is a ring in $d=2$. 

The non-normalized wavelet at scale $a$ is then obtained from the mother as in \eqref{eq:def:box}: $\Psi_a(x) = \Psi_1(x/a)$.
As in Section \ref{sec:framework}, all convolutions involving $\Psi_a$ can be normalized by using either the volume or the population, but each of the two terms of the wavelet now has to be normalized separately, using its own volume or population.

For the central ball of radius $a$ and centered around $x$, we write $V_a=c_d a^d$ for its geometric volume, $k_a(x)$ its  population as in \eqref{eq:continuous-local:mass}, and $M_a(x)$ its local mass as in \eqref{eq:continuous-local:value}. 
For the outer shell between radius $a$ and $2^{1/d} a$ and centered around $x$, we write $V^R_a = V_{{2^{1/d}} a} - V_a = V_a$ for its geometric volume, $k^R_a(x) = k_{2^{1/d}a}(x) - k_a(x)$ for its occupied volume and $M^R_a(x)=M_{{2^{1/d}}a}(x)-M_a(x)$ for its local mass. The superscript $R$ refers to the {\em ring} shape of the object when $d=2$.

The {volume-normalized} coefficient is thus naturally
\begin{align}
    W_{\Vol}(a,x) &= \frac{M_a(x)}{V_a} - \frac{M^R_a(x)}{V^R_a}\\
        &=\frac{M_a(x)}{V_a} - \frac{M_{{2^{1/d}}a}(x)-M_a(x)}{V_a} = \frac{(\Psi_a * A)(x)}{V_a}.
    \label{eq:top-hat-volume}
\end{align}

Replacing geometric volumes by occupied populations gives the {population-normalized} coefficient
\begin{align}
    W_{\Pop}(a,x) &=\frac{M_a(x)}{k_a(x)} -\frac{M^R_a(x)}{k^R_a(x)}  \\
             &= T_{\Pop}(a,x) - T_{\Pop}^R(a,x) \,, \label{eq:top-hat-population}
\end{align}
where we have used $T_{\Pop}(a,x)$ from \eqref{eq:average-occupied} for the central ball, and defined equivalently $T^R_{\Pop}(a,x)$ for the surrounding shell. As in \eqref{eq:average-occupied}, this definition requires $k_a(x)>0$ and $k^R_a(x)>0$.

Both $W_{\Vol}(a,x)$ and $W_{\Pop}(a,x)$ compare the average in the ball of radius $a$ with the average in the surrounding shell with the same volume, but the former uses volume normalization and the latter uses population normalization.
If the amplitude $A$ is constant, $W_{\Pop}(a,x)$ vanishes exactly, even if the ball and the shell contain different populations $k_a(x)\neq k^R_a(x)$, while this is not the case for $W_{\Vol}(a,x)$, which requires the ball and the shell to contain the same populations in order to vanish. 

We can relate the two coefficients $W_{\Vol}(a,x)$ and $W_{\Pop}(a,x)$ by writing
\begin{align}
V_a W_{\Vol}(a,x) &= M_a(x) - M^R_a(x) \\
        &= k_a(x) T_{\Pop}(a,x) - k^R_a(x) T_{\Pop}^R(a,x) \\
        &= \tfrac12(k_a+k^R_a)\left(T_{\Pop}(a,x)-T^R_{\Pop}(a,x)\right) +\tfrac12(k_a-k^R_a)\left(T_{\Pop}(a,x)+T^R_{\Pop}(a,x)\right), \nonumber \\
        &= \tfrac12 k_{{2^{1/d}}a}{(x)} W_{\Pop}(a,x) + \tfrac12 (\Psi_a * S)(x) \left(T_{\Pop}(a,x)+T_{\Pop}^R(a,x) \right)   \\
        \mathrm{so}\quad W_{\Vol}(a,x)&=\frac{k_{{2^{1/d}}a}(x)}{V_{{2^{1/d}}a}}\,W_{\Pop}(a,x) + \frac{\bar T_{\Pop}(a,x)}{V_a} W^S(a,x)\,, \label{eq:top-hat-identity}
\end{align}
with
\begin{equation}
    W^S(a,x) = (\Psi_a * S)(x) = k_a(x)-k^R_a(x) ,\qquad \mathrm{and} \qquad
    \bar T_{\Pop}(a,x)=\tfrac12\left(T_{\Pop}(a,x)+T^R_{\Pop}(a,x) \right).
    \label{eq:top-hat-identity-terms}
\end{equation}

$W^S(a,x)$ is the non-normalized top-hat coefficient of the support indicator $S$.
$\bar T_{\Pop}(a,x)$ is the arithmetic mean of two local averages, performed on different but very similar populations.
The expression \eqref{eq:top-hat-identity} has two terms: the first one is interesting, as it probes the fluctuations of the field ---~with $W_{\Pop}(a,x)$~--- whereas the second one probes the fluctuations of the support via $W^S(a,x)$.
The first term has a prefactor that measures the total population or density under the wavelet, while the second term has a prefactor which is just a local average of the field $A$; both prefactors are insensitive to the fluctuations of $A$ and $k$.

\subsection{{Moment Functions and their Scaling Exponents}}
The moment functions are defined using either the "full" global average \eqref{eq:global:full} or the "support" one \eqref{eq:global:support}, applied to the {volume-normalized} or {population-normalized} coefficients:
\begin{alignat}{3}
    &Z^{W_{\Vol}}_{\mathrm{full}}(q,a) &&=\langle|W_{\Vol}(a,x)|^q\rangle_{\mathrm{full}} &&\sim a^{\zeta^{W_{\Vol}}_{\mathrm{full}}(q)} \label{eq:zeta:W:full} \\
    &Z^{W_{\Vol}}_{\mathrm{support}}(q,a) &&=\langle|W_{\Vol}(a,x)|^q\rangle_{\mathrm{support}} &&\sim a^{\zeta^{W_{\Vol}}_{\mathrm{support}}(q)} \label{eq:zeta:W:supp} \\
    &Z^{W_{\Pop}}_{\mathrm{support}}(q,a) &&=\langle|W_{\Pop}(a,x)|^q\rangle_{\mathrm{support}} &&\sim a^{\zeta^{W_{\Pop}}_{\mathrm{support}}(q)} \label{eq:zeta:Wn:supp}
\end{alignat}

The "full" and "support" global averages defined in section~\ref{sec:global_averages} are now applied to $G(a,x)=|W_{\Vol}(a,x)|^q$. They are thus related as in Section \ref{sec:box:scalings} and \eqref{eq:full_vs_support} leads to

\begin{equation}
    \boxed{\zeta^{W_{\Vol}}_{\mathrm{full}}(q)=\zeta^{W_{\Vol}}_{\mathrm{support}}(q)+(d-D_0).}
    \label{eq:top-hat-full-exponent}
\end{equation}

\label{sec:tophat-exponents}

Before using \eqref{eq:top-hat-identity} to relate the scalings in \eqref{eq:zeta:W:supp} and \eqref{eq:zeta:Wn:supp}, let us recall that while the wavelet ensures that $V^R_a=V_a$, there is a priori no equality of the populations $k_a(x) \neq k^R_a(x)$. For a scale-invariant support with dimension $D_0$, the total population of the wavelet around a point $x$ is $k_{{2^{1/d}}a}(x) \sim ({2^{1/d}}a)^{D_0}$, so because $D_0<d$ there are more points in the ball than in the shell: 
\begin{align}
k^R_a(x) = k_{{2^{1/d}}a}(x) - k_a(x) \sim ({2^{1/d}}a)^{D_0} - a^{D_0} \sim (2^{D_0/d}-1)a^{D_0} \,, \quad \text{so} \quad k^R_a(x) < k_a(x) \,.
\end{align}    
We nevertheless have $(\Psi_a * S)(x) = k_a(x) -k^R_a(x) \sim (2 - 2^{D_0/d})k_a(x) \sim a^{D_0}$ as long as $D_0<d$. 

The term $\bar T_{\Pop}(a,x)$ can safely be assumed to scale exactly as $T_{\Pop}(a,x)$, so its $q$-order moment globally averaged over the support scales with the exponent $\zeta^{T_{\Pop}}_{\mathrm{support}}(q)$ from \eqref{eq:scaling_occupied_support}.

We now restrict ourselves to $q>0$: the moments of $W_{\Vol}$ and $W_{\Pop}$ do not exist for $q\le-1$, and the argument below does not apply to $-1<q<0$. Negative orders are analyzed with leaders in Section~\ref{sec:signed:numerical}.
We can write the scaling of each of the two terms in \eqref{eq:top-hat-identity} after raising them separately to the power $q$ and taking the "support" global average: 
\begin{align}
    \left\langle \Big|\frac{k_{2^{1/d}a}(x)}{V_{2^{1/d}a}}\,W_{\Pop}(a,x) \Big|^q\right\rangle_\mathrm{support} 
        &\sim  a^{q(D_0-d)} a^{\zeta^{W_{\Pop}}_{\mathrm{support}}(q)} \label{eq:scaling:p1} \\
    \quad \mathrm{and} \quad 
     \left\langle \Big|\frac{\bar T_{\Pop}(a,x)}{V_a} W^S(a,x) \Big|^q\right\rangle_\mathrm{support} 
        &\sim a^{q(D_0-d)} a^{\zeta^{T_{\Pop}}_{\mathrm{support}}(q)} \label{eq:scaling:p2}
\end{align}

At small scales the moment of order $q$ of $W_{\Vol}(a,x)$ follows the smaller exponent of \eqref{eq:scaling:p1} and \eqref{eq:scaling:p2}, so
\begin{equation}
    \boxed{\zeta^{W_{\Vol}}_{\mathrm{support}}(q) = -q(d-D_0) + \min\left\{\zeta^{W_{\Pop}}_{\mathrm{support}}(q),\zeta^{T_{\Pop}}_{\mathrm{support}}(q)\right\} }.
    \label{eq:top-hat-support-exponent}
\end{equation}

We then have to consider two different situations.

\medskip
{\bf For a positive field such as a cascade}, the difference between two neighboring averages scales as the averages themselves, so $\zeta^{W_{\Pop}}_{\mathrm{support}}(q)=\zeta^{T_{\Pop}}_{\mathrm{support}}(q)$, and \eqref{eq:top-hat-support-exponent} reads $\zeta^{W_{\Pop}}_{\mathrm{support}}(q)-\zeta^{W_{\Vol}}_{\mathrm{support}}(q)=q(d-D_0)$, which is identical to \eqref{eq:zeta:rel_local}. Subtracting \eqref{eq:top-hat-full-exponent} from \eqref{eq:top-hat-support-exponent} leads to the same relation as \eqref{eq:combined-shift}: $\zeta^{W_{\Pop}}_{\mathrm{support}}(q)-\zeta^{W_{\Vol}}_{\mathrm{full}}(q)=(q-1)(d-D_0)$. The analysis of a positive field is therefore performed identically by boxes or top-hat wavelets.

\medskip

{\bf For a signed field with Hurst regularity $0<H<1$}, such as a fractional Brownian field or an MRW, $\bar T_{\Pop}(a,x) \sim T_{\Pop}(a,x) \sim \mathrm{const}$; this is precisely why the analysis with boxes fails. So $\zeta^{T_{\Pop}}_{\mathrm{support}}(q)=0<\zeta^{W_{\Pop}}_{\mathrm{support}}(q)$ and \eqref{eq:scaling:p2}
dominates in \eqref{eq:zeta:W:supp}; \eqref{eq:top-hat-support-exponent} then reads
\begin{equation}
   \boxed{ \zeta^{W_{\Vol}}_{\mathrm{support}}(q) =-q(d-D_0) } \,, \label{eq:top-hat-signed-support}
\end{equation}
and inserting it into \eqref{eq:top-hat-full-exponent} then leads to
\begin{equation}
   \boxed{ \zeta^{W_{\Vol}}_{\mathrm{full}}(q) =-(q-1)(d-D_0) } \,.  \label{eq:top-hat-signed}
\end{equation}
More importantly, $\zeta^{W_{\Pop}}_{\mathrm{support}}(q)$ is nothing but the scaling exponent one would obtain when analyzing $A$ on a complete support, {\em i.e.}, when $D_0=d$ and $S(x)=1$ $\forall x\in {\mathbb R}^d$, hence $k_a(x)=k^R_a(x)$ and $W^S(a,x)=0$, $\forall x\in {\mathbb R}^d$. Indeed, $W_{\Pop}(a,x)$ is the difference between two averages, with each average being normalized by its own population. So $W_{\Pop}(a,x)$ is unchanged when a constant is added to $A$; it is therefore a normalized combination of increments of scales of order $a$. So its moments scale as those of the increments, independently of $D_0$. We thus expect $W_{\Pop}(a,x)$ to directly measure the regularity of the field $A$, independently of its support.

Note that the situation $D_0=d$ also arises when the support is random, although in that case $k_a(x)$ is only equal to $k^R_a(x)$ on average; hence $W^S(a,x)$ does not vanish or scale as $a^{D_0}$ anymore. Instead, typical fluctuations of $k_a$ or of $k^R_a$ are expected to scale as the square root of the volume $V_a$, {\em i.e.}, as $a^{d/2}$, and so are fluctuations of their difference $W^S$. As a consequence, the term $(D_0-d)$ in \eqref{eq:scaling:p2} should be replaced by $-d/2$, while it stays unchanged and vanishes in \eqref{eq:scaling:p1}. The expression \eqref{eq:top-hat-support-exponent} is thus modified: $\zeta^{W_{\Vol}}_{\mathrm{support}}(q)$ is the minimum of $\zeta^{W_{\Pop}}_{\mathrm{support}}(q)$ (from \eqref{eq:scaling:p1}) and $-qd/2$ (from \eqref{eq:scaling:p2}). Since $-qd/2<0<\zeta^{W_{\Pop}}_{\mathrm{support}}(q)$, the second term dominates at small scales and the first one at large scales. We hence expect that the scaling of the field ---~as measured exactly by $\zeta^{W_{\Pop}}_{\mathrm{support}}(q)$ for all scales~--- is recovered by the support average of the volume-normalized coefficient $W_\Vol$ only above a cross-over scale that depends on the characteristics of both the field and the support. This cross-over is tested numerically in Section~\ref{sec:signed:numerical}.

\subsection{Population-Normalized $p$-Leaders}

The moments of $W_{\Pop}$ exist only for $q>-1$; to analyze negative-order moments, we introduce top-hat $p$-leaders, a direct generalization of the $p$-leaders defined from the coefficients of the discrete wavelet transform \cite{jaffard2016p,leonarduzzi2016p}.
\begin{align}
        \ell_\Pop(a,x)
        &=\bigg[\frac{1}{k_a(x)\,k_{3a}(x)}
        \sum_{a'\leq a}
        \sum_{S(x')=1,\ \|x'-x\| \leq 3a}
        |W_{\Pop}(a',x')|^p\,k_{a'}(x')\bigg]^{1/p}.
    \label{eq:population-multiscale-leaders}
\end{align}
These top-hat $p$-leaders aggregate the population-normalized coefficients (hence $k_{a'}(x')$) over neighboring locations ($3a$) and finer scales ($a'\le a$, among the analyzed radii).
Using $\ell_\Pop(a,x)$ as direct drop-in replacements for the top-hat coefficients $W_\Pop(a,x)$ from \eqref{eq:top-hat-population}, we define the same moment functions as in \eqref{eq:zeta:Wn:supp}, denoted $Z^{\ell_{\Pop}}_{\mathrm{support}}(q,a)$, with exponents $\zeta^{\ell_{\Pop}}_{\mathrm{support}}(q)$.
As in \eqref{eq:average-occupied} and \eqref{eq:top-hat-population}, this definition requires that $k_a(x)>0$, which also ensures $k_{3a}(x)>0$. 

Since $\ell_{\Pop}$ is built from the coefficients $W_{\Pop}$ only, we expect its exponents to be those of the field for all $q$; we verify this numerically in Section~\ref{sec:signed:numerical}. We do not consider leaders built from $W_{\Vol}$, whose exponents \eqref{eq:top-hat-signed-support} and \eqref{eq:top-hat-signed} carry no information on the field.

\subsection{Numerical Validation}
\label{sec:signed:numerical}

To test the scalings of all the moment functions introduced in the previous section, we analyze the same field $A$ observed on four different supports. 

{\bf Multifractal Random Walks.}
For the field $A$, we use the multifractal random walk (MRW)~\cite{bacry2001multifractal,bacry2003log}:
We denote by $\eta_\epsilon$ a Gaussian noise on $\mathbb{R}^2$, regularized at the scale $\epsilon$, such that
\begin{equation}\label{eq:omega}
\mathrm{Cov}\big(\eta_\epsilon(x),\eta_\epsilon(y)\big)=\lambda^2\ln_+\frac{L}{\|x-y\|+\epsilon},
\qquad s_\epsilon^2=\operatorname{Var}(\eta_\epsilon)=\lambda^2\ln\frac{L}{\epsilon}\,,
\end{equation}
where $L$ is the integral scale and $\ln_+(u)=\max(\ln u,0)$,

and by $G_H$ a fractional Gaussian noise of exponent $H$, independent of $\eta_\epsilon$, with a stationary covariance decaying as $\|h\|^{2H-2}$ at large lags $h$. The MRW is then obtained by a fractional integration of order one of the product $e^{\eta_\epsilon}G_H$\cite{bacry2001multifractal}:

\begin{equation}
A(x)=\frac1{2\pi}\int_{\mathbb R^2}\Big(\frac1{\|x-y\|}-\frac1{\|y\|}\Big)\,e^{\eta_\epsilon(y)-s_\epsilon^2/2} G_H(dy)\quad(d=2)\,.
\end{equation}

We have chosen $\epsilon=1$ here. $H$ sets the first-order scaling exponent and $\lambda^2$ controls the curvature of the fluctuation spectrum. The theoretical spectrum is then for $\lambda^2/2<H<1$:
\begin{equation}
    \zeta_{\mathrm{MRW}}(q)
    = qH-\frac{\lambda^2}{2}q(q-1).
    \label{eq:mrw-spectrum}
\end{equation}
For $\lambda^2=0$, this spectrum reduces to the linear Gaussian reference $qH$.
As detailed in Section~\ref{sec:tophat-exponents}, the population-normalized top-hat coefficients are expected to scale with the exponents $\zeta^{W_{\Pop}}_{\mathrm{support}}(q) = \zeta_{\mathrm{MRW}}(q)$, in the range $|q|<q^*=\sqrt{2d/\lambda^2}$ here.

We generate ten two-dimensional realizations of an MRW with $H=0.7$ and $\lambda^2=0.04$ ---~so $q^*=10$~--- on a $2048\times2048$ grid using the \textit{Multivariate Multifractal Field Synthesis} toolbox \cite{RouxFieldSynthesis}. 

\medskip

{\bf The four different supports.}
Each realization of the MRW field is then observed on {either} the complete image, a uniform random support, a Sierpiński support, or {a carpet support} (Fig.~\ref{fig:mrw-four-supports}). 
\begin{figure}[pos=!htbp]
    \centering
    \includegraphics[width=.99\textwidth]{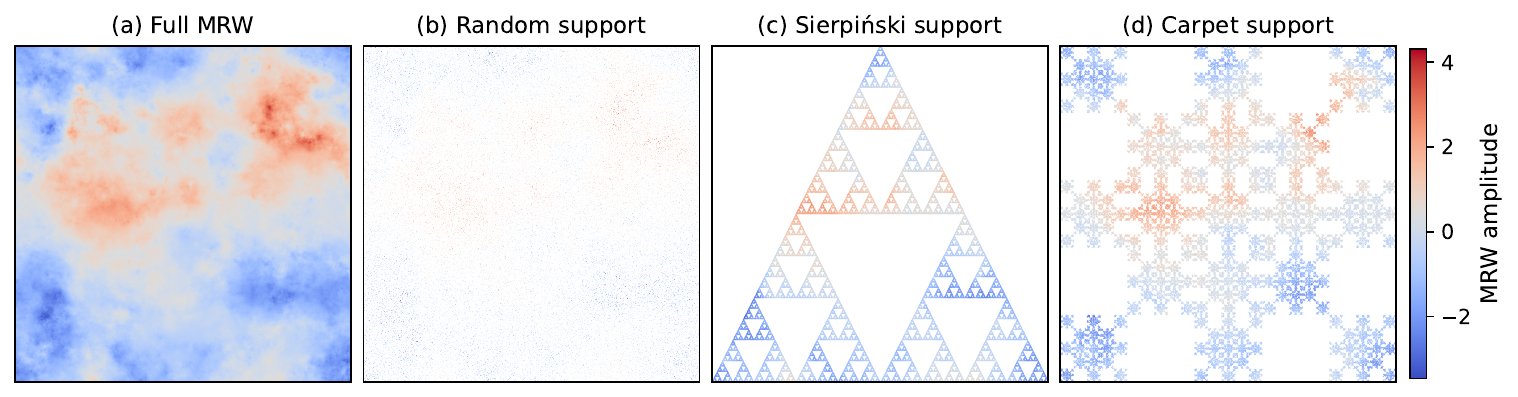}
    \caption{The same MRW realization on a $2048\times2048$ grid, observed on (a) the full grid, (b) a random support, (c) a Sierpiński support, and (d) a carpet support. Available pixels represent $100\%$, $18.12\%$, $1.94\%$, and $2.25\%$ of the grid, respectively. The full grid and the random support have dimension $D_0=d=2$; the Sierpiński and carpet supports are monofractal, with $D_0=\log 3/\log 2\simeq 1.58$ and $D_0=\log 17/\log 5\simeq 1.76$, respectively. Colors show MRW amplitudes using the same color scale. Unobserved locations are left blank (NaN).}
    \label{fig:mrw-four-supports}
\end{figure}

The random and Sierpiński supports are constructed as in Section~\ref{sec:positive}. The carpet support is also generated with GenFrac \cite{GenFrac}; it is monofractal with dimension $D_0=\log 17/\log 5\simeq 1.76$, and is the same for all realizations.
Each support is applied to each MRW realization as a mask. The MRW amplitudes are unchanged on the support, where $A(x)=0$ or $A(x)<0$ remain valid observations, and all the other locations are marked as missing (stored as NaN in practice). Missing locations count as zeros in the volume-normalized coefficients and are left out of the population-normalized ones. On each masked field we compute the top-hat coefficients $W_{\Vol}$ and $W_{\Pop}$, and the population-normalized top-hat leaders with $p=2$. We fit all the exponents over radii from $8$ to $362$ pixels, and report their mean and sample standard deviation over the ten realizations.

\medskip

Figure~\ref{fig:tophat-sierpinski} compares the two normalizations on the Sierpiński support. In panel (a) we plot the second moments of $W_{\Vol}$, with the full and the support averages, and of $W_{\Pop}$. Both volume-normalized moments decrease with the scale. Their slopes, $-(d-D_0)$ and $-2(d-D_0)$, are the ones predicted by \eqref{eq:top-hat-signed} and \eqref{eq:top-hat-signed-support}. The moment of $W_{\Pop}$ increases instead, with the slope $2H-\lambda^2$ of the MRW. These three power laws hold over most of the fitting range, and the curves leave them at smaller radii and, to a lesser extent, at the largest ones. Panel (b) gives the fitted exponents for $q$ between $0.5$ and $5$. Those of $W_{\Vol}$ are linear in $q$ and follow the predictions. Since the predictions depend on $D_0$ only, these exponents say nothing about the scaling of the MRW. Those of $W_{\Pop}$ follow the MRW spectrum \eqref{eq:mrw-spectrum}, with estimates slightly below it for $q\geq3$.
{Panel (c) repeats the test of panel (a) on the random support, for which $D_0=d$. The full and the support averages of $W_{\Vol}$ now coincide, as expected from \eqref{eq:top-hat-full-exponent} with $D_0=d$. The second moment of $W_{\Vol}$ has two regimes. At small scales it decreases with the slope $-qd/2=-2$ predicted in Section~\ref{sec:tophat-exponents}: the coefficient is dominated by the fluctuations of the number of observations in the ball and in the shell, and carries no information on the MRW. At large scales it increases with the slope $2H-\lambda^2$ of the MRW, {which is the slope recovered by $W_{\Pop}$.} It stays below it by a constant factor, close to the square of the fraction of observed pixels, which is the prefactor of the first term in \eqref{eq:top-hat-identity}. The two regimes meet at a cross-over scale of about $30$ pixels, where the moment of $W_{\Vol}$ is minimal. The moment of $W_{\Pop}$ has no cross-over: it follows the slope of the MRW. On this support, zero-filling therefore does not change the exponent of the field, but it hides it for smaller scales below the cross-over.}

Figure~\ref{fig:mrw-support-spectra} extends the test of the population normalization to the four supports. Panel (a) shows the exponents of the coefficients $W_{\Pop}$ for positive moment orders, and panel (b) those of the leaders, which also give access to negative orders. The estimates follow the same MRW spectrum on all four supports, although the supports have different dimensions and contain between $2\%$ and $100\%$ of the pixels. The largest differences appear for $q\geq3$ where the estimates on the Sierpiński and carpet supports fall slightly below the reference.

\begin{figure}[pos=!htbp]
    \centering
    \includegraphics[width=.9\textwidth]{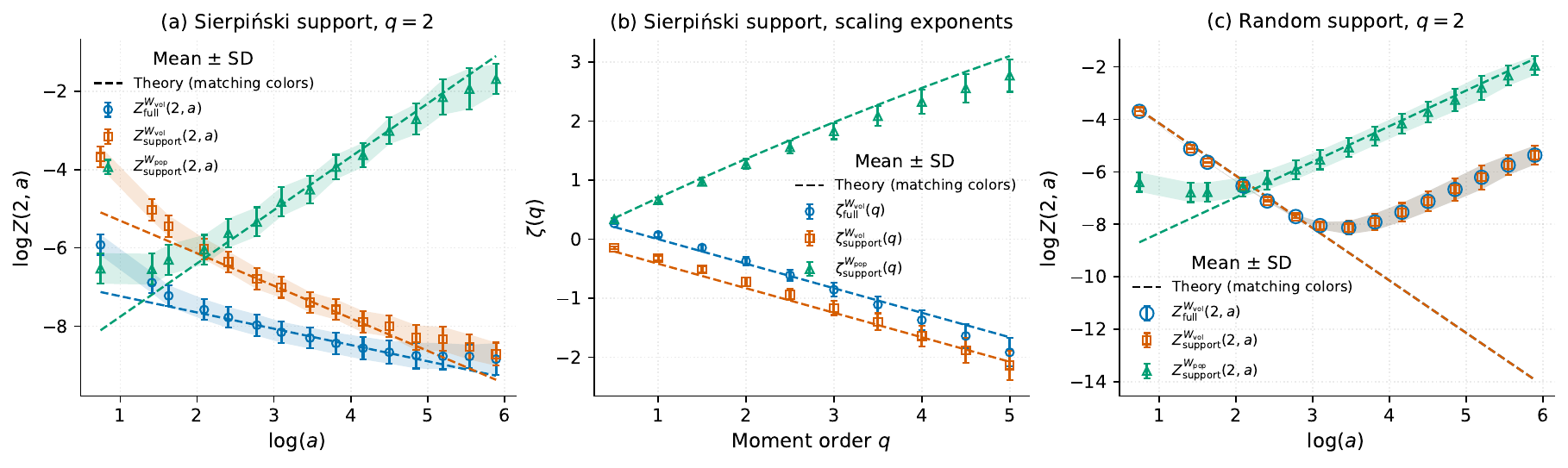}
          \caption{Top-hat coefficients of the MRW observed on the Sierpiński support, (a) and (b), and on the random support, (c). Blue circles and orange squares: volume-normalized coefficient $W_{\Vol}$ with the full and support averages; green triangles: population-normalized coefficient $W_{\Pop}$. (a) Logarithm of the second moments against $\log(a)$; dashed lines have the slopes $-(d-D_0)$, $-2(d-D_0)$ and $2H-\lambda^2$. (b) Scaling exponents for $q$ from $0.5$ to $5$, fitted over radii from $8$ to $362$ pixels; dashed lines show \eqref{eq:top-hat-signed}, \eqref{eq:top-hat-signed-support} and \eqref{eq:mrw-spectrum}, with $D_0=\log 3/\log 2$. (c) Same as (a) on the random support, where the full and support averages coincide; dashed lines have the slopes $-qd/2=-2$ and $2H-\lambda^2$. Markers show means over ten realizations, and error bars and shaded bands one sample standard deviation. In (a) and (c), dashed lines are anchored at the fourth radius.}
    \label{fig:tophat-sierpinski}
\end{figure}

\begin{figure}[pos=!htbp]
    \centering
    \includegraphics[width=.75\textwidth]{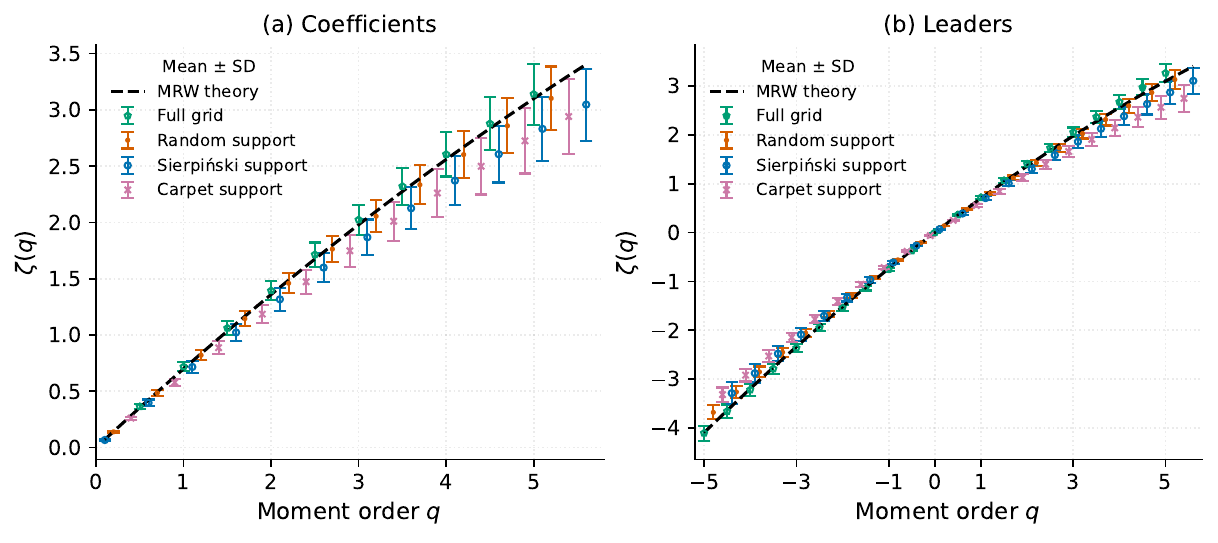}
   \caption{Scaling exponents estimated from the population-normalized top-hat analysis of the MRW for the four observation supports: full grid, random support, Sierpiński support and carpet support. (a) Exponents $\zeta^{W_{\Pop}}_{\mathrm{support}}(q)$ of the top-hat coefficients $W_{\Pop}$, for positive moment orders. (b) Exponents of the top-hat leaders with $p=2$, for moment orders between $-5$ and $5$. In both panels, markers show means over ten MRW realizations and error bars indicate one sample standard deviation. The black dashed curve shows the MRW reference spectrum $\zeta_{\mathrm{MRW}}(q)=qH-\lambda^2q(q-1)/2$. The moment orders of successive supports are shifted by $0.2$ so that the markers do not overlap. The random support is regenerated for each realization, while the Sierpiński and carpet supports remain fixed.}

    \label{fig:mrw-support-spectra}
\end{figure}

\section{Discussion and Conclusion}
\label{sec:conclusion}
\noindent {\bf Summary.}
In this work, we studied how filling missing observations with zeros affects the scaling of a spatial field. How much of the scaling we measure comes from the field itself, and how much comes from where we observe it? We first considered positive fields, such as lognormal cascades, where local averages describe how mass is distributed across scales. Once the gaps are filled with zeros, these averages also depend on the fraction of locations observed in each neighborhood. The estimated exponents then reflect both the mass distribution and the geometry of the observation support. For signed fields, such as multifractal random walks, we measure fluctuations by comparing the averages in a ball and in its surrounding shell. These two averages can differ even when all the observed values are the same: it is enough that the common value is nonzero and that the two regions contain different fractions of observed locations. On a fractal support, this effect can dominate the measured scaling. Population normalization removes the problem at its source by averaging only the available observations in each region. In our experiments, it recovered exponents close to the reference values for both types of fields.

\medskip
\noindent {\bf Positive fields.}
For positive fields, the influence of the support depends on the normalization and on the global average (Section~\ref{sec:positive}). With volume normalization and the full average, a single exponent mixes the scaling of the amplitudes with the geometry of the support. Box counting also mixes them, but in a different way, since it adds the term $(q-1)D_0$ to the population-normalized exponent. In contrast, the population-normalized exponent does not depend explicitly on $D_0$. Indeed, for the lacunar lognormal cascade, it is predicted to be $-mq(q-1)$ whatever the retention probability $c$. The estimates stay close to this prediction, both for the lacunar cascades and for a cascade without lacunarity ($c=1$) observed on a Sierpiński or on a random support (Fig.~\ref{fig:cascade-supports}).
The cascade model gives another way to see the role of the support. Compared with the case $c=1$, deleting sub-squares changes the box-counting exponent by $-(q-1)(d-D_0)$. Under the scaling assumptions of Section~\ref{sec:positive}, this is also the difference between the full volume-normalized exponent and the population-normalized one. The same relations therefore apply whether the support is produced by the cascade itself or imposed on the field afterwards. In both cases, separating the local normalization from the centers used for the global average makes it possible to relate the exponents obtained by convolution to those of box counting.

\medskip
\noindent {\bf Signed fields.}
For a signed field with {Hurst} regularity {$0<H<1$} observed on a support of dimension $D_0<d$, the two normalizations give different results. With volume normalization, the top-hat exponents are $-q(d-D_0)$ and $-(q-1)(d-D_0)$: they depend on the support only and say nothing about the field. With population normalization, they are the exponents of the field. Both statements are confirmed for the MRW observed on the Sierpiński support (Fig.~\ref{fig:tophat-sierpinski}), where the three measured slopes follow the three predictions. The population-normalized leaders extend this result to negative moment orders: on the four supports, they recover the MRW spectrum (Fig.~\ref{fig:mrw-support-spectra}). The agreement is not perfect for $q\ge3$, where the estimates on the two sparse supports fall below the reference (Fig.~\ref{fig:mrw-support-spectra}a) which we attribute to finite-size effects at large scales and finite resolution at small scales (Fig.~\ref{fig:tophat-sierpinski}a). This effect becomes more important as $|q|$ increases.

{For $D_0=d$, {\em i.e.}, for a full-dimensional support, such as a random support which corresponds to ordinary missing data, our relations predict no difference: the population-normalized averages and leaders match the reference again.}
{This is not the case for the volume-normalized top-hat coefficients, which are still affected by zero-filling. Below a cross-over scale, their moments only follow the fluctuations of the number of observations, with the exponent $-qd/2$, and the scaling of the field only appears above this scale (Fig.~\ref{fig:tophat-sierpinski}c). For the support used here, which keeps $18\%$ of the pixels, the cross-over scale is about $30$ pixels, so that almost half of the analyzed scales are lost. For a random support of full dimension, zero-filling and volume-normalized coefficients only retain the reference exponents in a reduced range of scales. Population normalization has no such limitation.}
\medskip

\noindent {\bf Assumptions and limits.} The relations between exponents rest on the following assumptions:
\begin{itemize}
    \item The support is monofractal: the number of observations in a ball grows as $k_a(x)\sim a^{D_0}$ with the same $D_0$ at every observed location. The supports of the lacunar cascades are random and satisfy this only on average, and the relations still hold. On a multifractal support, $k_a(x)$ changes with location, so a single dimension no longer describes it, and the terms linear in $q$ must be replaced by the support's scaling exponents. We leave this case for future work.

    \item The field and the support are independent, as in our experiments, where the support is generated independently of the value of the field.

     \item The moment order is restricted: the relations that involve the full average hold for $q>0$, and the moments of $W_{\Pop}$ exist for $q>-1$, which is why negative orders are analyzed with leaders.

     \item Population normalization has a cost: a window must contain enough observations, so the smallest usable scale increases when the support becomes sparser. The top-hat coefficient $W_{\Pop}$ requires observations in both the ball and the shell, which removes further centers on sparse supports.
\end{itemize}

\medskip
\noindent {\bf Practical use.}
Although the present tests are limited to synthetic fields, the results suggest the following guidelines. The choice of normalization depends on what an empty location means. If it means that no observation is available, as with missing values, masks or point processes, the empty locations carry no information on the field and population normalization should be used. If, on the contrary, a zero is a true value of the field, such as the absence of rain, it belongs to the data. Population normalization then describes the nonzero values only, whereas volume normalization describes the field together with its support, so the two normalizations answer different questions.

The framework is written for any dimension $d$: for $d=1$, it can be applied to time series with missing entries.
It also applies to marked point processes, where the support is the set of points and the field is the mark \cite{lengyel2025bivariate}.

\medskip
\noindent {\bf Conclusion and perspectives.}
When a field is observed on an irregular support, normalizing local quantities by the number of available observations, and not by the volume of the neighborhood, gives the scaling exponents of the field for positive and for signed fields alike. Two extensions follow from the limits listed above. The first concerns fields that are not independent of their support. The second concerns multifractal supports, for which the terms linear in $q$ must be replaced by the scaling exponents of the support. On the applied side, the population-normalized coefficients and leaders can be used as they are on one-dimensional series with missing entries and on marked point processes \cite{lengyel2025bivariate}, and their use on real data is the natural next step.

\section*{Acknowledgments}
We thank the Institut des Mathématiques pour la Planète Terre  (IMPT) for financial support under the grant AMIECU.
We also thank P. Abry for the suggestion to use a lacunar lognormal cascade to check our findings.

\bibliographystyle{cas-model2-names}
\bibliography{refs}

\end{document}